# Charge- and Delay-Consistent Small-Signal Equivalent Circuit of GaN HEMTs

Erfan Shabani, Tanmay Chavan, Sorena Shadzinavaz, Umesh K. Mishra, and Elaheh Ahmadi

***Abstract*—An accurate fit to the S-parameters does not guarantee that the elements of a small-signal equivalent circuit are physically meaningful. This paper presents a modified small-signal equivalent circuit for GaN HEMTs in which the four capacitances of the intrinsic two-port network are the derivatives of the gate and drain charges (charge consistency) and each delay corresponds to an identified physical process (delay consistency). A distributed-channel analysis shows that the negative drain–source capacitance commonly reported in the triode region is a channel delay interpreted as a capacitance. The modified circuit adds three current sources that represent the transit charge of the velocity-saturated channel, with the transit time as the only new parameter. The method is verified on a simulated N-polar deep-recess GaN HEMT, for which the terminal charges, the potential, and the electron density are known at every bias. The proposed circuit makes the drain capacitances consistent with the simulated drain-side charge, decomposes the transconductance delay into identified contributions, and reproduces the S-parameters with a median residual (mean $|\Delta S|$) of 0.004% from 1 to 50 GHz over 775 bias points.**

## I. INTRODUCTION

GaN HEMTs dominate high-power microwave and millimeter-wave amplification, and the technology continues to advance in both frequency and efficiency at W band [1], [2]. The N-polar orientation reverses the polarization of the heterostructure, placing the barrier under the channel. As a result, the ohmic contacts are made directly to the channel material, and a natural back barrier improves charge confinement. In a deep-recessed structure, adding a GaN cap helps in suppressing dispersion, while a recess under the gate can bring the gate close to the electrons [3]. Deep-recess N-polar GaN HEMTs that exploit these properties have demonstrated record power density and power-added efficiency at 94 GHz [4]–[7].

Small-signal equivalent-circuit modeling [8]–[11] is central to the development and use of such devices. The extracted elements provide a physical basis for understanding and comparing devices: the intrinsic capacitances and transconductance determine the cutoff frequency, the delays reveal the carrier transport in the channel, and the extrinsic elements identify the parasitics that limit high-frequency performance. The same elements form the basis of compact models, whose RF behavior is fitted to them [12], [13] and which allow the device to be used in circuit design and simulation [14].

An equivalent circuit that accurately reproduces the S-parameters at a given bias is not unique, and an accurate fit alone does not guarantee that its elements are physically meaningful. Two further properties are therefore required. First, the capacitive elements should be the derivatives of the gate charge and of the charge on the drain side of the channel, the two bias-dependent functions from which a large-signal model is constructed [15]–[17], such that each charge integrates path-independently across the bias plane [18], [19]. Second, each delay should correspond to a physical process in the device and appear in the circuit branch that carries that process. These requirements are referred to as charge consistency and delay consistency, respectively, and are defined in Section II.

Previous studies have found charge consistency difficult to satisfy on the drain side: the drain-side channel charge represented by the conventional circuit is not a state function of the terminal voltages [20], and the energy non-conservation of the conventional capacitances [21] and the negative drain–source capacitance extracted in the triode region [22], [23] reflect the same problem. Delay consistency has received less attention, because the transconductance delay is usually extracted only as a fitting parameter [8], [9].

This paper presents an extraction that yields a charge- and delay-consistent small-signal equivalent circuit for GaN HEMTs. First, a distributed-channel analysis shows that the negative drain–source capacitance of the triode region is a channel delay interpreted as a capacitance. Second, the transit charge of the velocity-saturated region, which existing circuits omit, is added as current sources whose only new parameter is the transit time. Third, every element, including the transit time, is obtained in closed form from the frequency response, without numerical optimization. The method is verified on a simulated device, for which the terminal charges, the potential, and the

(*Corresponding author:* Erfan Shabani.)

Erfan Shabani, Tanmay Chavan, Sorena Shadzinavaz, Umesh K. Mishra, and Elaheh Ahmadi are with the Department of Electrical and Computer Engineering, University of California, Santa Barbara, CA 93106 USA (e-mail: erfanshabani@ucsb.edu).

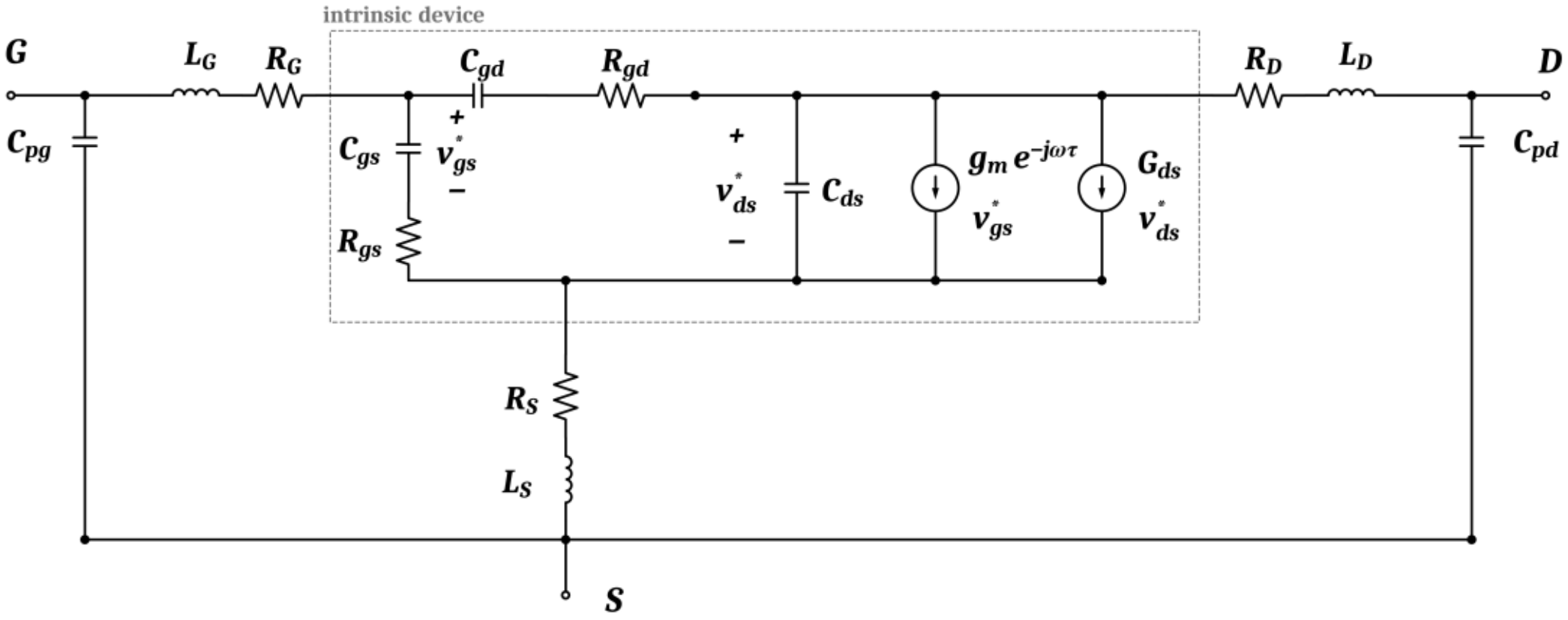

Fig. 1. The conventional small-signal equivalent circuit. The access elements are the series resistances and inductances of the three terminals and the access capacitances $C_{pg}$ and $C_{pd}$. In the intrinsic device, $C_{gs}$ and $C_{gd}$ are each in series with a resistance, $R_{gs}$ (also denoted $R_i$) and $R_{gd}$. The transconductance $g_m$ is controlled by the voltage across $C_{gs}$, and the output conductance $G_{ds}$ by the voltage across the intrinsic drain–source port.

electron density are known at every bias: the modified circuit satisfies both consistency conditions and fits the S-parameters across the bias plane with a median residual of 0.004%, without manual tuning.

## II. Conventional Circuit and Consistency Conditions

The small-signal behavior of a HEMT at a fixed bias is conventionally described by the equivalent circuit of Fig. 1 [8]–[11]. The access (extrinsic) elements are the series resistances $R_G$, $R_S$, and $R_D$ and their inductances. Between them, the intrinsic device is represented by $C_{gs}$ and $C_{gd}$, each in series with a resistance ($R_{gs}$ and $R_{gd}$) that accounts for the non-quasi-static charging of the channel, the drain–source capacitance $C_{ds}$, the transconductance $g_m$, controlled by the voltage across $C_{gs}$ with a delay $\tau$, and the output conductance $G_{ds}$.

The elements are conventionally extracted in two steps [8], [9], [24]–[26]. The extrinsic elements are assumed bias independent, although the access resistances of GaN HEMTs are known to vary with bias [27]–[29], and are extracted once from cold measurements: the inductances and access capacitances with the gate pinched off at zero drain bias [30], [31], and the series resistances with the gate forward biased [8], [32]. Methods differ in how much of the access capacitance is assigned to the extrinsic elements and in whether it is refined afterward [24], [25], [33]–[35]. The extrinsic elements are then de-embedded from the measured two-port network, and the intrinsic elements are extracted from the Y-parameters over frequency using the branch admittances implied by Fig. 1 (Appendix, steps 1–4).

The charges in the device are described by two bias-dependent functions, the gate charge $Q_g(V_{GS}, V_{DS})$ and the charge on the drain side of the channel $Q_d(V_{GS}, V_{DS})$ [15]–[17]. In the common-source configuration, the four capacitances of the intrinsic two-port network are the derivatives of these two functions,

$$
\begin{aligned}
C_{11} &= \partial Q_g/\partial V_{GS},\; C_{12} = \partial Q_g/\partial V_{DS} \\
C_{21} &= \partial Q_d/\partial V_{GS},\; C_{22} = \partial Q_d/\partial V_{DS}
\end{aligned}
\tag{1}
$$

which, in terms of the elements of Fig. 1, are

$$
\begin{aligned}
C_{11} &= C_{gs} + C_{gd}, \\
C_{12} &= C_{21} = -C_{gd}, \\
C_{22} &= C_{ds} + C_{gd}.
\end{aligned}
\tag{2}
$$

While many conventional extraction methods fit these elements independently, (1) and (2) show that the intrinsic elements are not independent of one another. Since $Q_g$ and $Q_d$ are functions of the bias, each pair of capacitances derived from the same charge, $C_{11}$ and $C_{12}$ from $Q_g$ and $C_{21}$ and $C_{22}$ from $Q_d$, referred to below as the gate capacitances and the drain capacitances, must have equal mixed second derivatives [18], [19]:

$$
\begin{aligned}
\partial C_{11}/\partial V_{DS} &= \partial C_{12}/\partial V_{GS} \\
\partial C_{21}/\partial V_{DS} &= \partial C_{22}/\partial V_{GS}
\end{aligned}
\tag{3}
$$

Equivalently, $Q_g$ and $Q_d$ obtained by integrating the gate and drain capacitances of (1) must not depend on the integration path. This condition is referred to as charge consistency in what follows, and is not always satisfied by the extraction techniques reported in the literature.

Charge consistency is required whenever terminal charges are constructed by integrating bias-dependent small-signal capacitances, as in charge-conserving large-signal models [36]–[38]. Capacitances extracted from measured devices often violate it [21]–[23]; the early table-based models therefore had to specify an integration path [19], and direct-extraction methods instead obtain the charge functions from large-signal waveforms [39].

The second requirement concerns the delays. The delay observed at the terminals has long been decomposed into the transit time under the gate, the charging of the gate through the access resistances, and the delay of the drain-side depletion region [40], [41], yet in the equivalent circuit the transconductance delay $\tau$ is a fitting parameter with no link to these processes [8], [9], and the delay with which the channel charge responds to $V_{DS}$ is not represented at all. An equivalent circuit is therefore called delay consistent here when each of its delays corresponds to a single identified process, is placed in the branch that carries that process, and appears only once; the delay observed at the terminals is then the sum of the delays of the processes that produce it rather than a fitting parameter.

## III. The Simulated Device

The analysis is carried out on a simulated device rather than a measured one, because the charge, potential, and electron density inside it are known everywhere and at every bias, and because it is free of pads, noise, and instrument limits.

The structure simulated in this work is an N-polar deep-recess GaN MISHEMT with $L_{\mathrm{sg}}$ = 100 nm, $L_{\mathrm{g}}$ = 100 nm, $L_{\mathrm{gd}}$ = 300 nm, and a gate width of 1 mm; its cross section is shown in Fig. 2. Transport is modeled with the drift-diffusion model and a high-field mobility model in Sentaurus Device [42], so the electrons saturate in velocity without overshoot. The source and drain contact resistances are 0.1 Ω·mm, and the gate resistance is 2 Ω·mm (2 Ω for the 1-mm width). The structure has no pads, so the extrinsic capacitances of Fig. 1 are absent, and the simulation does not include magnetic induction, so there are no inductances either. Of the extrinsic elements, only the series resistances therefore remain.

S-parameters were simulated from 1 to 50 GHz (used here in 0.5-GHz steps) at 775 bias points on a 0.2-V grid, with $V_{\mathrm{DS}}$ from 0 to 6 V and $V_{\mathrm{GS}}$ from −4.8 to 0 V. At every bias point, the simulation also exports the drain current, the charges on the three electrodes, and the electron density and electrostatic potential on the mesh.

## IV. THE DISTRIBUTED CHANNEL

The channel of a FET can be modeled as a distributed RC network, with the channel resistance distributed along the transport direction and the gate-to-channel capacitance distributed in the transverse direction, as shown in Fig. 3(a). A modulation applied at any terminal reaches the rest of the channel only by charging this network, so every conductive response carries an associated delay [16], [43], [44]. At the frequencies of interest, the charging time of the network is short compared with the signal period, so its response can be expanded to first order in $\omega$, which reduces the distributed network to the lumped elements from which the equivalent circuit is constructed [44], [45]. The same first-order term, however, can be represented by a resistance in parallel with a capacitance [Fig. 3(b)] or by a delay on the conductance [Fig. 3(c)] [9], [46], [47], and both fit the data equally well. The choice between them must therefore come from the physics of the network, which this section examines.

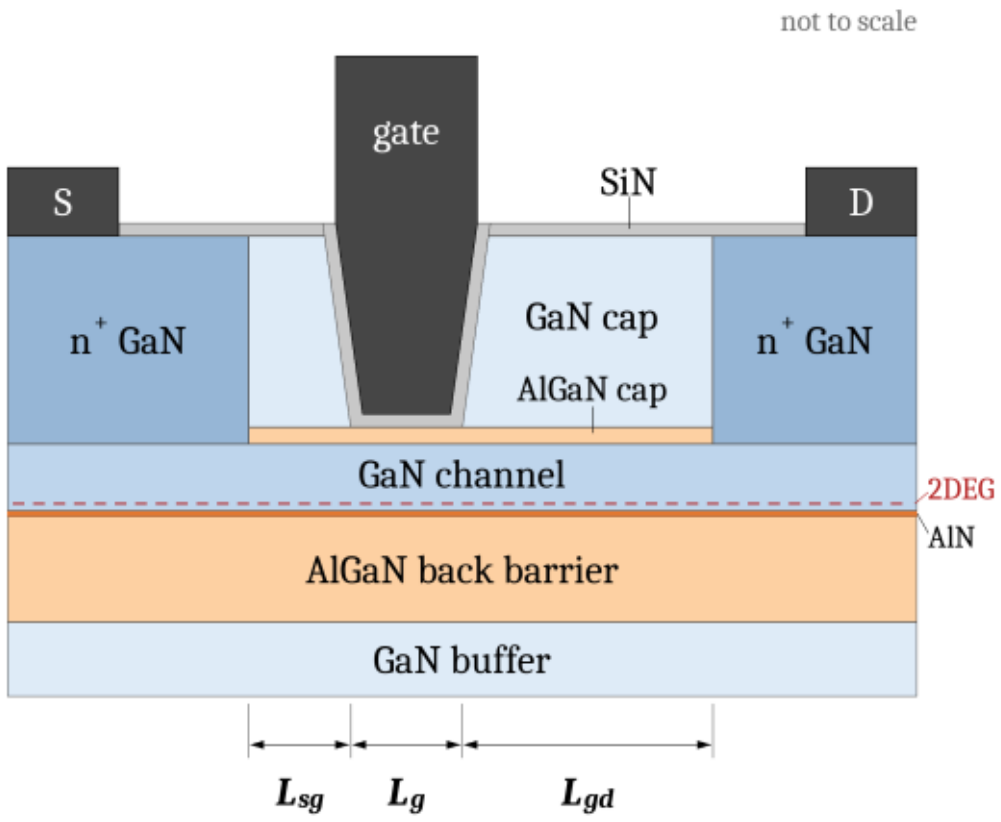

Fig. 2. Schematic cross section of the simulated device (not to scale). The gate metal sits in a recess through the GaN cap, and the SiN between the metal and the AlGaN cap is the gate dielectric. The gate length $L_{\mathrm{g}}$ is the length of the foot of the recess, and the two-dimensional electron gas (2DEG) lies at the bottom of the GaN channel.

The analysis below assumes the gradual channel approximation. The position along the channel under the gate is denoted by $x$, which runs from the source end at $x = 0$ to the drain end at $x = L$. The channel resistance and the gate-to-channel capacitance per unit length are $r(x)$ and $c(x)$, so that $R_{\mathrm{ch}} = \int r(x)\,\mathrm{d}x$ and $C_{\mathrm{g}} = \int c(x)\,\mathrm{d}x$. All voltages, currents, and charges below are small-signal quantities at angular frequency $\omega$. The channel potential at $x$ is $v(x)$ and the gate potential is $v_{\mathrm{g}}$, both referred to the source. The channel current at $x$ is $i(x)$, positive toward the drain, and the charge stored in the element $\mathrm{d}x$ at $x$ is $\mathrm{d}Q(x)$, therefore

$$dQ(x) = c(x)\,[\,v_g - v(x)\,]\,dx \tag{4}$$

$$\partial v/\partial x = -r(x)\,i(x) \tag{5}$$

$$\partial i/\partial x = -j\omega c(x)\,[\,v(x) - v_g\,] \tag{6}$$

Let $u(x)$ be the sensitivity of the channel potential at $x$ to the drain voltage, with the gate voltage held fixed,

$$u(x) = \partial v(x)/\partial V_{DS} \tag{7}$$

At dc, $u(x) = R(x)/R_{\mathrm{ch}}$, where $R(x)$ is the channel resistance between the source end and $x$, so $u$ rises from 0 at the source end to 1 at the drain end. Consider a drain modulation $v_{\mathrm{d}}$ with $V_{\mathrm{GS}}$ held constant. Expanding (5) and (6) to first order in $\omega$ and requiring the total potential drop along the channel to equal $v_{\mathrm{d}}$ gives the response of the gate and drain currents to the drain voltage [16], [44]:

$$\begin{aligned} \mathrm{Im}\{Y_{12}\}/\omega &= -\int_0^L c\,u\,dx \\ \mathrm{Re}\{Y_{22}\} &= G_{ds} = 1/R_{ch} \\ \mathrm{Im}\{Y_{22}\}/\omega &= \int_0^L c\,u^2\,dx \end{aligned} \tag{8}$$

The real part is the dc conductance of the channel, which corresponds to the circuit element $G_{\mathrm{ds}}$. The imaginary parts are integrals of the capacitance distribution $c(x)$ weighted by powers of $u$. Using integrals in (8), one can write $Y_{\mathrm{ds}}$ as

$$Y_{ds} = Y_{22} + Y_{12} = G_{ds} - j\omega \int_0^L c\,u(1-u)\,dx \tag{9}$$

Since $u$ is the fraction of an applied modulation that reaches $x$, it must satisfy $0 \le u \le 1$ along the channel, so $u(1 - u)$ is non-negative when the gradual channel approximation is valid. Therefore, the first-order term is imaginary and negative, indicating a lag. In contrast, a capacitance across the branch would carry a displacement current that leads the voltage and would enter (9) as $+j\omega C$. Therefore, $Y_{ds}$ can be shown as a negative capacitance ($C_{ds}^{app} = -\int_0^L c\,u(1-u)\,dx$) in parallel with $G_{\mathrm{ds}}$ (Fig. 3(b)), or as a delay on $G_{\mathrm{ds}}$ as shown in (10) (Fig. 3(c))

$$\begin{aligned} Y_{ds} &= G_{ds}(1 - j\omega\tau_{ds}) \\ \tau_{ds} &= 1/G_{ds} \int_0^L c\,u(1-u)\,dx \end{aligned} \tag{10}$$

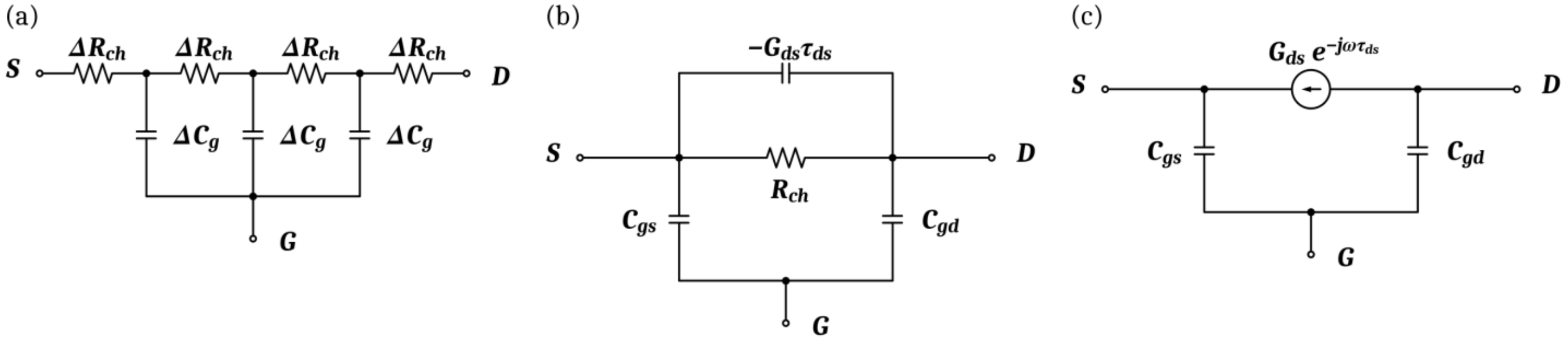

Fig. 3. (a) The gated channel as a distributed RC network, with $\Delta R_{\text{ch}}$ in series and $\Delta C_{\text{g}}$ in shunt. (b), (c) Two representations of the same first-order drain–source branch (9): (b) the channel resistance $R_{\text{ch}}$ in parallel with the apparent negative capacitance implied by (9), $-C_{\text{g}}/6$ on the cold channel [22]; (c) the delayed conductance $G_{\text{ds}} = 1/R_{\text{ch}}$, drawn as a current source controlled by the voltage across it.

Equation (10) fixes this lag only to first order in $\omega$, so all the forms that can represent it, including a pure delay, a first-order RC response, or a series element, agree at first order and differ only at higher orders [46]–[48].

If the drain–source branch is instead modeled without the delay $\tau_{\text{ds}}$ on the conductance, the apparent capacitance must absorb the lag, and the extracted value becomes $C_{\text{ds}} - G_{\text{ds}}\tau_{\text{ds}}$ rather than $C_{\text{ds}}$. Where the lag term dominates, as in the triode region where the channel conductance is large, the extracted capacitance becomes negative, consistent with the negative drain–source capacitance reported in [22]; the negative value is therefore not a measurement or de-embedding artifact but a lag interpreted as a capacitance.

## V. Charge-Consistency Test of the Conventional Circuit

In this section, we test whether conventional equivalent circuits satisfy charge consistency, as defined in Section II, on the simulated device.

For testing charge consistency, the capacitance matrix of (1) is integrated from a reference corner of the bias plane to each bias point [19] along two rectangular paths, one sweeping $V_{\text{GS}}$ first and the other $V_{\text{DS}}$ first. If charge consistency is satisfied, the two paths should give the same charge [21], [49].

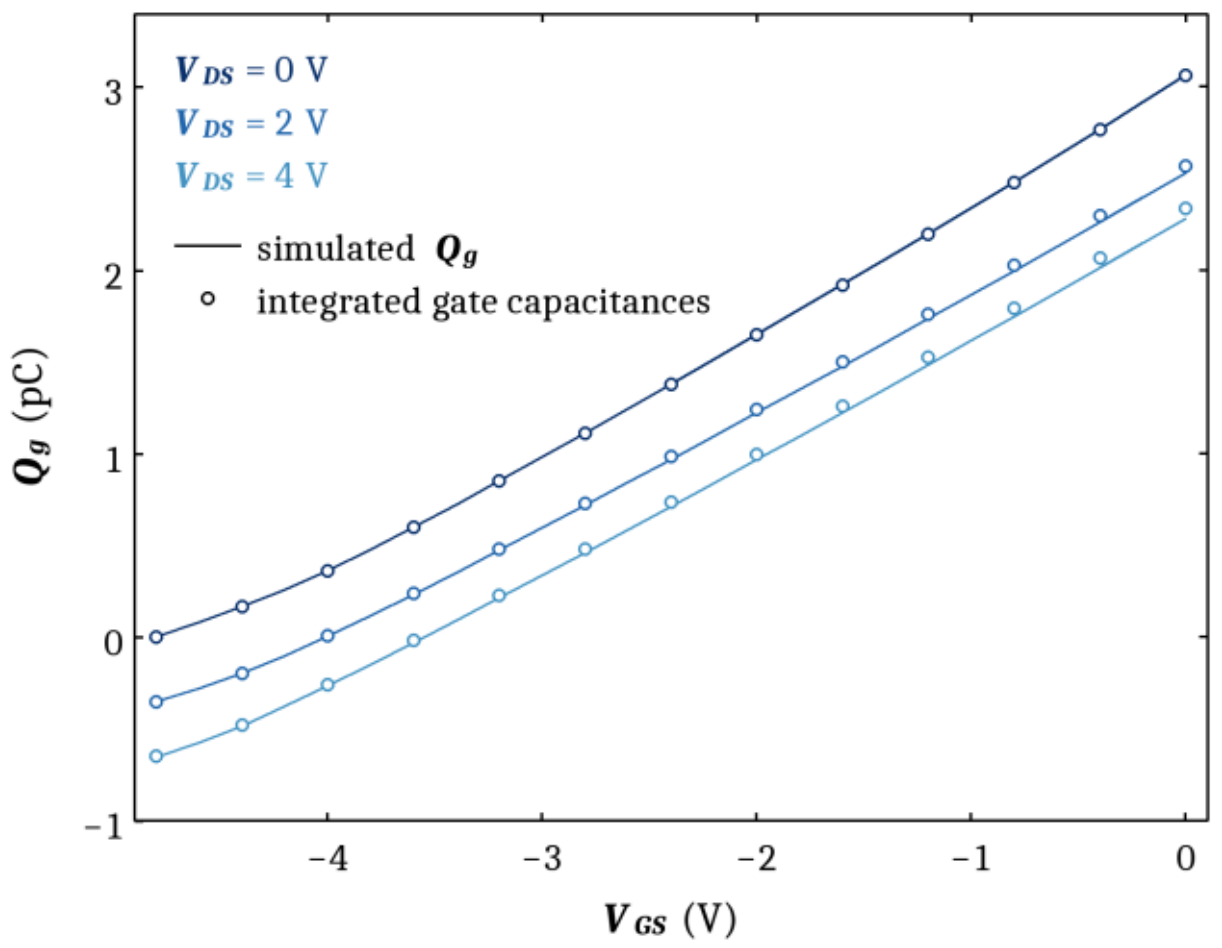

Fig. 4. Gate charge compared with the simulation. Lines: $Q_{\text{g}}$ exported from the simulation; circles: $Q_{\text{g}}$ integrated from the extracted gate capacitances (average of the two integration paths), both referenced to the pinch-off corner.

$$Q_g(V_{GS}, V_{DS}) - Q_g^0 = \int (C_{11}\, dV_{GS} + C_{12}\, dV_{DS}) \tag{11}$$

$$Q_d(V_{GS}, V_{DS}) - Q_d^0 = \int (C_{21}\, dV_{GS} + C_{22}\, dV_{DS}) \tag{12}$$

On the simulated device, the values of $Q_{\text{g}}$ integrated along the two paths differ by a median of 0.71% of its 3.9-pC range. Moreover, the gate charge was compared directly with the value obtained from TCAD (Fig. 4, Table I). Over 775 bias points, the two agree to within 0.45% in the median and 1.9% at worst.

In contrast, the drain charge does not satisfy charge consistency. Following common practice [8], [9], $C_{\text{ds}}$ is taken as $\text{Im}\{Y_{\text{ds}}\}/\omega$, and, as discussed in Section IV, if a delay is added to $G_{\text{ds}}$, the measured $\text{Im}\{Y_{\text{ds}}\}/\omega$ becomes $C_{\text{ds}} - G_{\text{ds}}\tau_{\text{ds}}$. Table I summarizes the test. Without the delay, the median difference between the values of $Q_{\text{d}}$ integrated along the two paths is 8.0% of its 2.6-pC range; with $\tau_{\text{ds}}$ set to its cold-channel value, $G_{\text{ds}}\tau_{\text{ds}} = C_{\text{g}}/6$ (Fig. 3), it falls to 3.9% but remains far above the gate value. No choice of $\tau_{\text{ds}}$ can close the gap. The missing contribution is the charge of the velocity-saturated region, which no element of the conventional circuit represents; Section VI identifies it and adds it to the circuit, and the last row of Table I anticipates the result.

**TABLE I**
Charge-Consistency Test on the Simulated Device

| Capacitances and extraction | Two-path difference, median (%) | Deviation from TCAD charge, median (%) |
| --- | --- | --- |
| Gate ($C_{11}$, $C_{12}$), any extraction | 0.71 | 0.45 (1.9 worst) |
| Drain ($C_{21}$, $C_{22}$), conventional [8], [9] | 8.0 | 54 |
| Drain, with cold-channel delay $\tau_{\text{ds}}$ | 3.9 | — |
| Drain, this work (Section VI) | 1.0 | 1.7 (4.0 worst) |

Percentages of the range of each charge: $Q_{\text{g}}$, 3.9 pC, and $Q_{\text{d}}$, 2.6 pC, over the 775 bias points for the two-path difference and the gate deviation; $Q_{\text{d}}$, 1.0 pC, over the saturation region ($V_{\text{DS}} \geq 3$ V and $V_{\text{GS}} \geq -3$ V) for the drain deviation.

## VI. Transit Charge of the Velocity-Saturated Channel and Its Delays

### *A. The Transit Charge*

Under the gate, in the gradual channel approximation, the sheet density $n_{\text{s}}$ at position $x$ is set by the local gate-to-channel voltage $v_{\text{g}} - v(x)$, and the stored charge is given by (4). Toward the drain end of the channel, however, the electrons reach the saturation velocity; there the gradual channel approximation is no longer valid and (4) no longer holds. Over this velocity-saturated region, the electron density is instead fixed by the current through continuity,

$$n_s = \frac{I_D}{q\, v_{sat}\, W} \tag{13}$$

with $v_{sat}$ the saturation velocity and $W$ the gate width. Due to current continuity and assuming $v_{sat}$ is constant, $n_s$ is constant across the region [Fig. 5(a)]. The total electron charge stored in the region of length $L_{sat}$ is therefore $Q_t = qn_sWL_{sat} = I_DL_{sat}/v_{sat}$, which can be written as

$$Q_t = I_D\, \tau_t \tag{14}$$

where $\tau_t = L_{sat}/v_{sat}$ is the time an electron takes to cross the velocity-saturated region, that is, the transit time. Equation (14) is the central observation of this section: $Q_t$ is set by the current, not by a local potential, so no element of Fig. 1 represents it. Because $I_D$ responds to the gate voltage through $g_m$ and to the drain voltage through $G_{ds}$, a gate modulation changes $Q_t$ by $g_m\tau_t$ per volt whereas a drain modulation changes it only by $G_{ds}\tau_t$ per volt; since $g_m \gg G_{ds}$, the gate modulates $Q_t$ far more strongly than the drain does. Conventional extractions represent both $Y_{12}$ and $Y_{21}$ by the same capacitance $C_{gd}$ (Fig. 1), which is correct only while the charge is potential controlled as in (4). The transit charge, however, is imaged partly on the gate and partly on the drain, and the two terminals modulate it by very different amounts, so the coupling it adds is nonreciprocal ($C_{12} \neq C_{21}$) and cannot be represented by a capacitor alone.

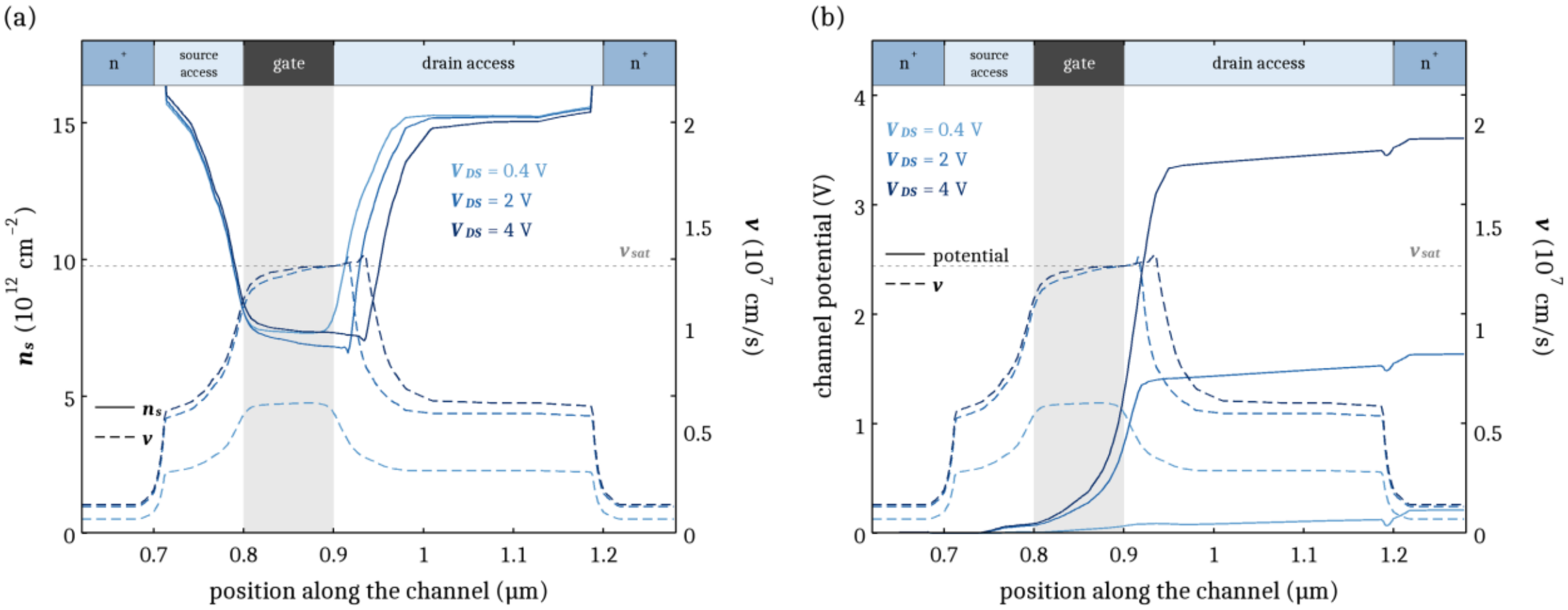

Fig. 5. Channel of the simulated device at $V_{GS} = -1$ V for three drain biases. Solid lines (left axes): (a) electron sheet density and (b) channel potential along the channel. Dashed lines (right axes): electron velocity $v = I_D/(q\ n_s\ W)$, with the saturation velocity $v_{sat}$ marked. The strip at the top of each panel names the $n^+$ contact regions, the access regions, and the gate, whose length $L_g$ is shaded. At $V_{DS}$ = 2 and 4 V the velocity reaches $v_{sat}$ toward the drain end of the gate and stays there until 20 and 40 nm past the gate edge, respectively.

## *B. Delays and the Image Current Sources*

The transit charge does not appear at the terminals instantly, which is the origin of the delays. A gate modulation first charges $C_{gs}$ through $R_{gs}$, with time constant $R_{gs}C_{gs}$; only then does the current entering the velocity-saturated region change. The electrons then take $\tau_t$ to cross the region, so its charge takes $\tau_t$ to build up; because they move at the constant velocity $v_{sat}$, the region fills uniformly and the change in current is seen at the drain with an average delay of $\tau_t/2$. A third, smaller contribution arises because the gate image of the drain-driven transit charge, which lags by the same transit, is subtracted from $Y_{12}$ when the transconductance branch $Y_m = Y_{21} - Y_{12}$ is formed (Appendix). The delay $\tau$ that the conventional circuit fits to the transconductance is therefore the sum of three contributions,

$$\tau = R_{gs}C_{gs} + \frac{\tau_t}{2} + \frac{G_{ds}}{g_m}\frac{\tau_t}{2} \tag{15}$$

which the conventional circuit lumps into a single fitting parameter and cannot separate. Read backwards, (15) gives the transit time from quantities that the conventional extraction already provides, and with it the gate–drain branch capacitance that includes the transit charge,

$$\begin{aligned} \tau_t &= \frac{2(\tau - R_{gs}C_{gs})}{1 + \dfrac{G_{ds}}{g_m}} \\ C_{gd} &= -\frac{\mathrm{Im}\{Y_{12}\}}{\omega} + \frac{G_{ds}\tau_t}{2} \end{aligned} \tag{16}$$

In (16), $-\mathrm{Im}\{Y_{12}\}/\omega$ is the measured gate–drain capacitance. It is smaller than the potential-controlled $C_{gd}$ because the gate image of the drain-driven transit charge, $G_{ds}\tau_t/2$, enters $Y_{12}$ with the opposite sign: raising the drain voltage removes charge from under the gate but adds charge to the saturated region. The response of the drain charge to the gate voltage, $C_{21}$ in (A8), contains in addition the drain image of the gate-driven transit charge, $g_m\tau_t/2$, which is why $C_{12} \neq C_{21}$. The drain–drain entry becomes

$$C_{22} = C_{ds} + C_{gd} - \frac{G_{ds}\tau_t}{2} \tag{17}$$

where the transit term is the drain image of the drain-driven transit charge, which (A2) reads together with $C_{ds}$ and $C_{gd}$.

In the proposed intrinsic equivalent circuit (Fig. 6), the transit charge is represented by three current sources added to the circuit of Fig. 1, one for each image that a terminal modulation produces: (i) the drain image of the gate-driven transit charge, $g_m\tau_t/2$ per volt of $v^*_{gs}$, the voltage across $C_{gs}$, beside the transconductance; (ii) the drain image of the drain-driven transit charge, $G_{ds}\tau_t/2$ per volt of $v^*_{ds}$, beside the output conductance; and (iii) the gate image of the drain-driven transit charge, $G_{ds}\tau_t/2$ per volt of $v^*_{ds}$, between gate and source. The gate image of the gate-driven transit charge follows the same voltage as $C_{gs}$ and is absorbed into it (Section VII-A). Both conductances carry the full transit time $\tau_t$, so each delay sits in the branch that carries the process producing it, as delay consistency requires. The frequency dependence of the sources is derived next.

Consider the gate-driven source first. An electron that is a fraction $s$ of the way across the region carries the current from a time $s\tau_t$ earlier, and its image on the drain grows with its position: none of it is on the drain when it enters the region and all of it is there when it leaves, so the drain share is $s$. Averaged over a uniformly filled region this share is 1/2, which is why the drain images half of the transit charge.

$$\begin{aligned} i_{td} &= j\omega \left(g_m v^*_{gs}\right) \frac{\tau_t}{2} h(\omega) \\ h(\omega) &= 2\int_0^1 s\, e^{-j\omega\tau_t s}\, \mathrm{d}s \\ &= \frac{2[1-(1+j\omega\tau_t)\,e^{-j\omega\tau_t}]}{(j\omega\tau_t)^2} \end{aligned} \tag{18}$$

$$g_m e^{-j\omega\tau_t} v^*_{gs} + i_{td} = g_m \frac{1-e^{-j\omega\tau_t}}{j\omega\tau_t} v^*_{gs} \tag{19}$$

Equation (19) is the total drain current driven by the gate, that is, the conduction current averaged over the time the electrons take to cross the region. To first order in $\omega$, it reduces to a single delay of $\tau_t/2$, the second term of (15), which is the delay that a single-delay fit of the circuit of Fig. 1 extracts.

Under a drain modulation, the current entering the region changes by $G_{ds}$ per volt of $v^*_{ds}$, and the same electrons cross the region with the same delay. The gate images each of them with the complementary share $1 - s$, largest where the electron enters and zero where it leaves. This gate image is the current source between gate and source in Fig. 6, which carries current from the gate to the source,

$$\begin{aligned} i_{tg} &= j\omega \left(G_{ds}\, v^*_{ds}\right) \frac{\tau_t}{2} k(\omega) \\ k(\omega) &= 2\int_0^1 (1-s)\, e^{-j\omega\tau_t s}\, \mathrm{d}s \\ &= \frac{2[j\omega\tau_t - 1 + e^{-j\omega\tau_t}]}{(j\omega\tau_t)^2} \end{aligned} \tag{20}$$

The drain image of the same electrons, $i'_{td}$, has the form of $i_{td}$ in (18) with $g_m v^*_{gs}$ replaced by $G_{ds}v^*_{ds}$, and is the source beside $G_{ds}$ in Fig. 6. Because the gate and drain shares sum to one, $h(\omega) + k(\omega) = 2(1 - e^{-j\omega\tau_t})/(j\omega\tau_t)$, and the delayed conduction current and its two images add to

$$G_{ds}e^{-j\omega\tau_t}v^*_{ds} + i'_{td} + i_{tg} = G_{ds}v^*_{ds} \tag{21}$$

so the transit charge cancels in the output branch at every order in $\omega$, and $G_{ds}$ and $C_{ds}$, which are read from $Y_{ds}$, are unaffected by it.

### *C. Verification on the Simulated Device*

Figs. 5(a) and (b) show the electron density and the channel potential along the channel at three drain biases, respectively. The dashed curves are the electron velocity obtained from the current and the sheet density through (13). At the two higher drain biases, the velocity reaches the saturation velocity toward the drain end of the gate and remains there until a few tens of nanometers past the gate edge, whereas at the lowest drain bias it stays well below it. Over the velocity-saturated region, the density is constant at about $7.4 \times 10^{12}$ $cm^{-2}$ while the potential rises by about 3 V. Over the 256 bias points of the saturation region ($V_{DS} \geq 3$ V and $V_{GS} \geq -3$ V), the density under the drain side of the gate follows (13) on a single line to within 2.1% rms, with $v_{sat} = 1.3 \times 10^7$ cm/s.

At $V_{DS} = 4$ V and $V_{GS} = -1$ V, the bias point of Table II, three values of the gate–drain capacitance can be compared. The moment $\int c\, u\, \mathrm{d}x$, which (8) assigns to $C_{gd}$, is 153 fF; the measured gate–drain capacitance, $-\mathrm{Im}\{Y_{12}\}/\omega$, is 101 fF; and $C_{gd}$ obtained from (16) is 118 fF. The 30% difference between the values from (8) and (16) is charge in the saturated region, which (8) treats as potential controlled although in the device it is controlled by the current.

The exported electrode charges also separate the two responses of the drain. The drain electrode charge gives $\partial Q_d/\partial V_{DS} = 165$ fF, compared with $C_{22} = 162$ fF, within 2%, so the response of the drain to its own voltage is a charge on the drain electrode. It gives $\partial Q_d/\partial V_{GS} = -161$ fF, however, compared with $C_{21} = -311$ fF from (A8): the drain metal holds only 52% of the drain's response to the gate.

The other half lies in the channel. The velocity-saturated region continues past the gate edge into the drain access region

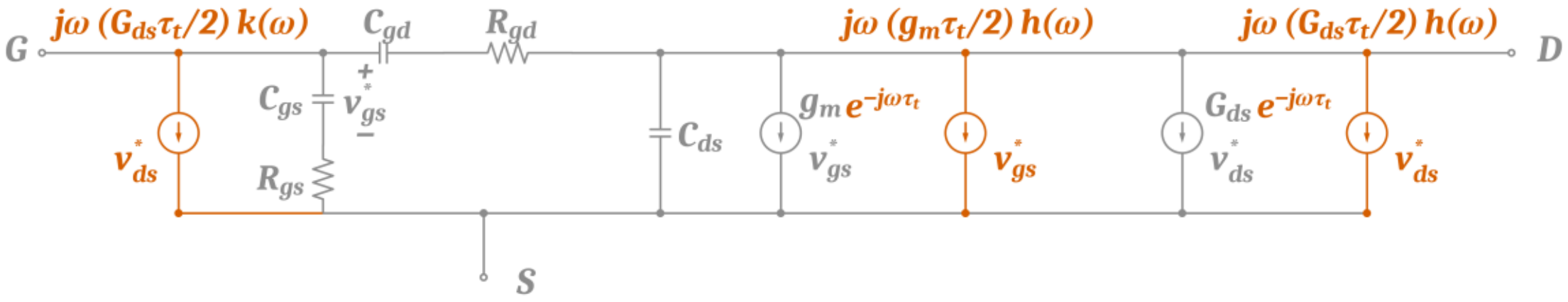

Fig. 6. Our proposed intrinsic small-signal equivalent circuit with the transit charge added; elements already in Fig. 1 are gray. The transconductance and the output conductance carry the full transit time $\tau_t$.

(Fig. 5), so part of the charge that the current carries lies there. The electrons that leave the velocity-saturated region still carry the current through the access region toward the drain contact, and the gate changes their number through the current. Adding the electron charge in the access region between the drain-side edge of the gate and the $n^+$ contact to the electrode charge gives $\partial Q_d/\partial V_{GS} = -298$ fF as the median over the saturation region and −308 fF at this bias point, within 1% of $C_{21}$, whereas for the drain voltage the electrode charge alone already matches $C_{22}$.

Fig. 7 makes the same comparison in terms of charge. The drain charge obtained by integrating $C_{21}$ from (A8) along $V_{GS}$ from pinch-off agrees with the combined electrode and access-region charge to within 1.7% of its 1.0-pC range in the median over the saturation region and 4.0% at worst. By comparison, the electrode charge alone differs by 46%, and the drain charge obtained with the conventional $C_{21} = -C_{gd}$ differs by 54%.

This additional drain charge is therefore the current-supplied charge in the access region just past the gate, which the gate controls through the current. The agreement requires the access region to start at the edge of the gate metal at the top of the recess (Fig. 2), 23 nm beyond the gate edge of Fig. 5. The same exported charges give $\tau_t = Q_t/I_D = 0.78$ ps, between 0.76 and 0.80 ps over nine bias points.

At $V_{DS} = 4$ V and $V_{GS} = -1$ V, the extracted elements (Table II) give $G_{ds}/g_m = 0.088$, so the third term of (15) is 9% of the second, and $\tau_t = 0.74$ ps from (16), close to the 0.78 ps obtained from the exported charge.

Over the saturation region, $\tau_t$ has a median of 0.75 ps and ranges from 0.66 to 0.84 ps. The fraction of $\tau$ due to the transit charge, $a = 1 - R_{gs}C_{gs}/\tau$, has a median of 0.72 and ranges from 0.70 to 0.74.

The factor of one half in (15) relies on the assumption that the region fills uniformly. This assumption can be checked by using the exported transit time in place of (16): the share of the transit charge imaged on the gate is then $(\tau - R_{gs}C_{gs})/[(1 + G_{ds}/g_m)\tau_t] = 0.47$ at this bias point, close to the assumed 0.5.

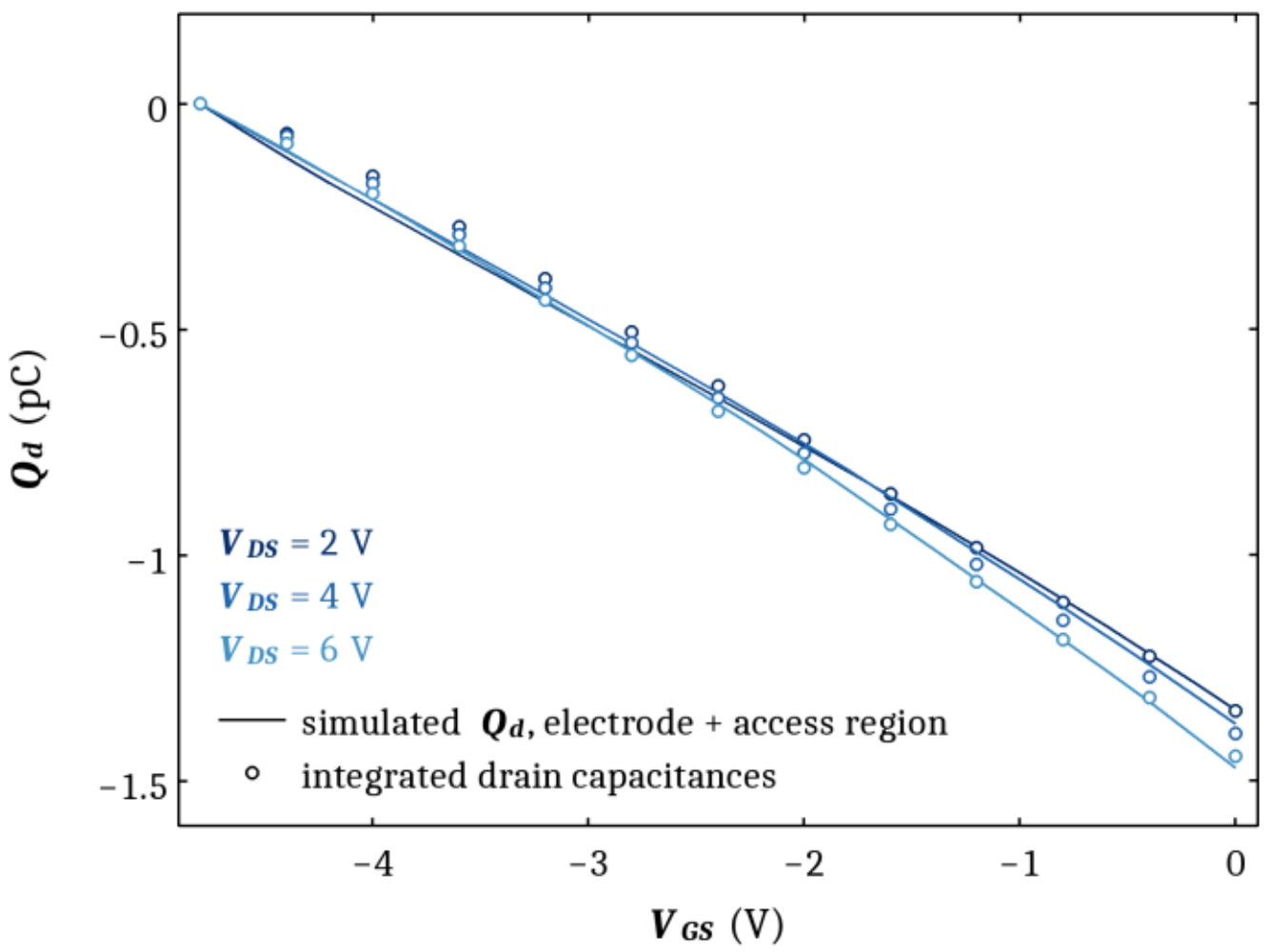

Fig. 7. Drain charge compared with the simulation. $Q_d$ integrated from the drain capacitances along $V_{GS}$ at three drain biases, with $C_{21}$ from (A8), compared with the exported drain electrode charge plus the electron charge in the access region between the drain edge of the gate and the $n^+$ contact; each curve is referenced to pinch-off at its own $V_{DS}$.

With these elements, the drain capacitances of (1) are $C_{21} = -C_{gd} - g_m\tau_t/2$ and $C_{22}$ from (17), while the gate capacitances are unchanged, since $C_{12} = -C_{gd} + G_{ds}\tau_t/2$ equals the measured $\mathrm{Im}\{Y_{12}\}/\omega$. Unlike a delay on the output conductance, which changes only $C_{22}$, the transit charge changes $C_{21}$, which is where the test was failing; the lag of $v^*_{ds}$ (Appendix, step 6) changes $C_{22}$ by less than 2.5 fF in saturation, and $C_{ds}$ remains positive.

The drain capacitances now pass the test of Section V: the median difference between the drain charges integrated along the two paths falls to 1.0% of the range of the drain charge, compared with 8.0% without a delay and 3.9% with the cold-channel delay, and comparable to the 0.71% of the gate charge (last row of Table I). The result does not depend on how the transit charge is divided between the gate and the drain, because $C_{21}$ and $C_{22}$ depend on it only through the measured gate–drain capacitance and the product $g_m(\tau - R_{gs}C_{gs})$. The drain capacitances therefore do correspond to a charge: the transit charge that has not yet reached the drain, carried by the drain branch of Fig. 6.

The sources of Fig. 6 differ from the elements they replace only at second order in $\omega$, so they can be distinguished only over frequency. Over the 256 saturation bias points from 1 to 50 GHz, with $g_m$, $G_{ds}$, $\tau_t$, and $R_{gs}C_{gs}$ fixed by the low-frequency extraction, the current delivered to the drain per volt of gate voltage, $Y_{21} - Y_{12}$ with the source of (20) returned to its own branch, follows (19) to within 0.021% rms, four times more closely than a single delay $\tau_t/2$ on the transconductance.

## VII. Extraction Procedure and Validation

The final circuit is that of Fig. 1 with the intrinsic part replaced by Fig. 6 and with every current moved by a drain modulation driven by $v^*_{ds}$ (Appendix, step 6). Every element is obtained in closed form from the S-parameters, without numerical optimization, and the two consistency conditions of Section II are then tested on the result.

**TABLE II**
Intrinsic Elements Extracted at $V_{DS} = 4$ V, $V_{GS} = -1$ V

| Element | Value | Remark |
|---|---|---|
| $g_m$ | 522 mS | |
| $G_{ds}$ | 46 mS | $G_{ds}/g_m = 0.088$ |
| $C_{gs}$ | 568 fF | includes 193 fF gate image of the transit charge |
| $R_{gs}$ | 0.28 Ω | 0.06 Ω in the triode region |
| $R_{gs}C_{gs}$ | 0.16 ps | |
| $\tau$ (single-delay fit) | 0.56 ps | $\tau - R_{gs}C_{gs} = 0.40$ ps |
| $\tau_t$ | 0.74 ps | 0.78 ps from the exported charge |
| $g_m\tau_t/2$ | 193 fF | drain image, gate-driven |
| $G_{ds}\tau_t/2$ | 17 fF | drain and gate images, drain-driven |
| $C_{gd}$ | 118 fF | $-\mathrm{Im}\{Y_{12}\}/\omega = 101$ fF |
| $\tau_{ds}$ | < 40 fs | |
| $C_{ds}$ | 61 fF | |
| $C_{21}$ | −311 fF | −161 fF on the drain metal alone |
| $C_{22}$ | 162 fF | 165 fF from the exported charge |

### *A. Extraction Procedure*

The procedure is given step by step in the Appendix; Table II lists the elements it yields at $V_{DS} = 4$ V and $V_{GS} = -1$ V, the bias point used in Section VI-C. The series resistances are extracted first by the cold-FET procedure and held fixed at every bias; at each bias point only they are de-embedded, since under bias the channel is part of the intrinsic device. The intrinsic elements then follow from the four branches of (A1), each read over the low band (1 to 5 GHz here), and (16) fixes $\tau_{\mathrm{t}}$ and the three sources of Fig. 6 without further fitting.

The gate–source branch also contains the gate image of the charge that the gate moves through the current, about one third of $C_{\mathrm{gs}}$ at this bias point (Table II). It follows the same voltage as $C_{\mathrm{gs}}$ and is read together with it: assigning it its own filling function $k(\omega)$ would raise $\tau_{\mathrm{t}}$ to 0.97 ps, against 0.78 ps from the exported charge, and increase the fit residual twelvefold. With the source of (20) returned to it, the gate–drain branch gives $C_{\mathrm{gd}}$. Finally, the lag of $v^{*}_{\mathrm{ds}}$, $\tau_{\mathrm{ds}} = (R_{\mathrm{gs}} + R_{\mathrm{gd}})C_{\mathrm{gd}}$, follows from the gate branches; on the cold channel $G_{\mathrm{ds}}\tau_{\mathrm{ds}} = C_{\mathrm{g}}/6$, the value used in Table I, and in saturation $\tau_{\mathrm{ds}}$ is below 40 fs and shifts $C_{\mathrm{ds}}$ by less than 2.5 fF.

The four capacitances of (1) then follow from (A8), and the extraction ends with the two consistency checks: the gradient tests (3), (11), and (12) on the gate and drain capacitances and, on this device, the comparisons with the exported charges in Figs. 4 and 7. Nothing in the procedure is adjusted to pass them.

### *B. Accuracy of the Fit*

Figs. 8(a) and (b) compare the circuit with the simulated S-parameters at $V_{\mathrm{DS}} = 4$ V and $V_{\mathrm{GS}} = -1$ V over the full band, with the elements of Table II re-embedded in the series resistances. The residual is defined as the magnitude of the difference between the modeled and simulated S-parameters, averaged over the band and the four parameters; because $|\Delta S|$ is dimensionless, it is given in percent as 100 times this average, not relative to $|S|$. Table III lists it over the 775 bias points, and Fig. 8(c) shows it versus $V_{\mathrm{GS}}$ at three drain biases.

**TABLE III**
S-PARAMETER RESIDUAL FROM 1 TO 50 GHz (%)

| Extraction | Median, 775 points | 90th percentile |
| --- | --- | --- |
| Conventional [8], [9], single delay | 0.025 | 0.055 |
| This work (Fig. 6) | 0.004 | 0.007 |

For comparison, Table III also lists the conventional procedure applied to the same data: a fully on cold-FET step and the extraction of [8], [9] with a single delay on the transconductance and $C_{\mathrm{ds}} = \mathrm{Im}\{Y_{\mathrm{ds}}\}/\omega$, re-embedded in its own series resistances. Its median residual is about six times larger.

### *C. Application to Measured Devices*

The same procedure applies to measured devices, with two additions: the pad capacitances and inductances must be removed before the cold-FET step, using the pinched-off cold measurement [30], [31], and the sum $R_{\mathrm{S}} + R_{\mathrm{D}}$ is taken from transfer-length measurements [50], the standard approach when the channel under the gate differs from the access regions, as in deep-recess and E-mode devices [51], [52]. The second-order terms discussed above are at the 0.01% level even on a noise-free simulated device, so a measurement will resolve them even less well; the two consistency conditions, which require only the low band, therefore remain the main criterion for choosing between equivalent-circuit representations.

## VIII. CONCLUSION

This paper presented a closed-form small-signal extraction for GaN HEMTs that is charge consistent, so that its gate and drain capacitances are the gradients of a gate charge and a drain charge, and delay consistent, so that each delay belongs to one identified process and sits in the branch that carries it. Both conditions were checked on a simulated N-polar deep-recess HEMT whose internal charges are known. A distributed-channel analysis showed that the negative drain–source capacitance of the triode region is a channel delay interpreted as a capacitance. The drain capacitances of the conventional circuit are not the gradient of any charge: the missing charge is the transit charge of the velocity-saturated region, whose density is set by the current rather than by the gate.

The circuit represents it by image current sources beside the transconductance and the output conductance and between gate and source, with both conductances carrying the full transit time, and every new element, including the transit time, is computed from quantities that the conventional extraction already provides. With these elements, the difference between the drain charges integrated along two paths falls from 8.0% to 1.0% of the range of the drain charge, and the S-parameters are reproduced with a median residual of 0.004% from 1 to 50 GHz over 775 bias points, six times lower than with the conventional extraction. The resulting capacitances integrate to the charges the device holds, so multi-bias S-parameters can provide path-independent charge functions for large-signal models. One question remains open: the uniform-filling assumption behind the factor of one half in (15).

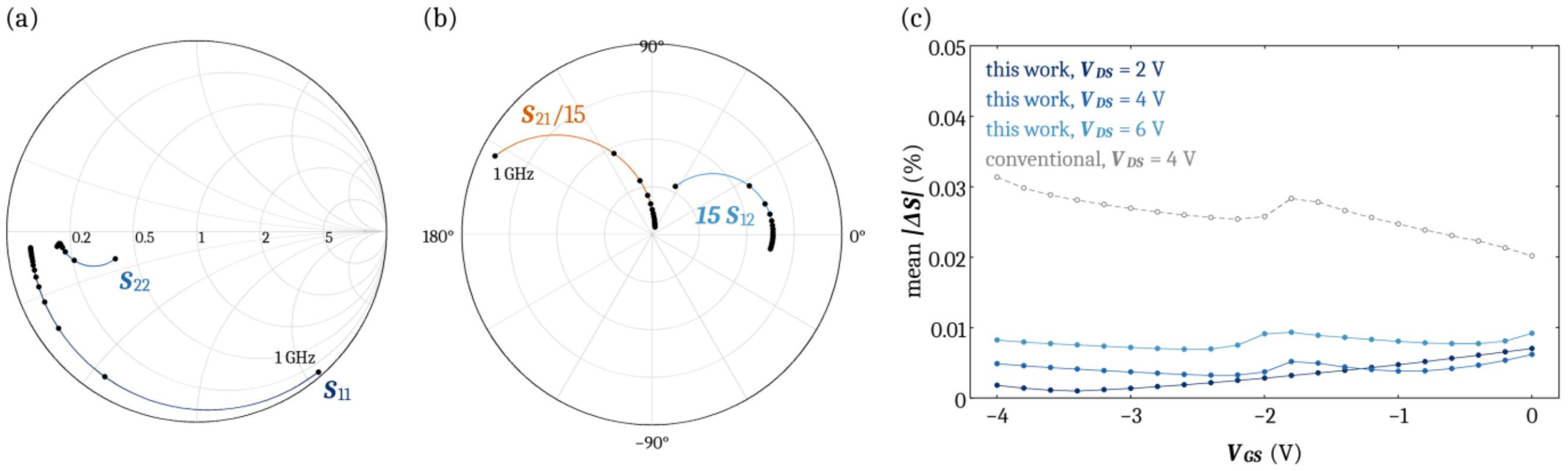

Fig. 8. Circuit compared with the simulated S-parameters. (a) $S_{11}$ and $S_{22}$ on the Smith chart and (b) $S_{21}/15$ and $15S_{12}$ on the polar chart at $V_{\mathrm{DS}} = 4$ V and $V_{\mathrm{GS}} = -1$ V from 1 to 50 GHz: simulation (dots, every 3 GHz) and the circuit of this work with all elements extracted as in Section VII-A (lines). (c) Residual (magnitude of the difference averaged over the band and the four parameters) versus $V_{\mathrm{GS}}$ at three drain biases for this work, and for the conventional extraction (first row of Table III) at $V_{\mathrm{DS}} = 4$ V.

## APPENDIX. THE INTRINSIC EXTRACTION

This appendix gives the procedure in the order in which it is applied at one bias point, starting from the intrinsic admittance matrix obtained after the series resistances are removed. First-order quantities are read over 1 to 5 GHz and phase slopes over 1 to 10 GHz, bands in which every branch is first order in $\omega$. The four branches are

$$\begin{aligned} Y_{gs} &= Y_{11} + Y_{12}, \quad Y_{gd} = -Y_{12} \\ Y_m &= Y_{21} - Y_{12}, \quad Y_{ds} = Y_{22} + Y_{12} \end{aligned} \tag{A1}$$

which is the split implied by Fig. 1. The source of (20) is connected between gate and source but driven by $v^*_{ds}$, so this split places it in $Y_{gs}$ with its own sign and in $Y_{gd}$ and $Y_m$ with reversed sign, and leaves $Y_{ds}$ free of it. The procedure therefore reads the branches with the source still in them, fixes the source from these values, and then removes it from the branches it enters.

1) The output branch. Over the band,

$$G_{ds} = \mathrm{Re}\{Y_{ds}\}, \quad C_{ds}^0 = \mathrm{Im}\{Y_{ds}\}/\omega \tag{A2}$$

where $C_{ds}{}^0$ is the delay-free value. The transit charge cancels in this branch at every order [see (21)], so both quantities are read directly and do not depend on the later steps.

2) The gate-source branch. A capacitance in series with a resistance has $1/Y = R + 1/(j\omega C)$, so over the band

$$C_{gs} = -\frac{1}{\omega\,\mathrm{Im}\{1/Y_{gs}\}}, \quad R_{gs} = \mathrm{Re}\{1/Y_{gs}\} \tag{A3}$$

The gate image of the gate-driven transit charge is read with this branch (Section VII-A), and $R_{gs}C_{gs}$ is the only delay the branch carries.

3) The transconductance. Referred to the voltage across $C_{gs}$,

$$\begin{aligned} g_m &= \left|Y_m\left(1 + j\omega R_{gs}C_{gs}\right)\right| \\ \tau - R_{gs}C_{gs} &= -\frac{\mathrm{d}}{\mathrm{d}\omega}\mathrm{arg}\left[Y_m\left(1 + j\omega R_{gs}C_{gs}\right)\right] \end{aligned} \tag{A4}$$

the magnitude being taken over the band and the slope over 1 to 10 GHz. The transit time then follows from (16), which fixes the sources of Fig. 6 with the filling functions of (18) and (20).

4) The gate–drain branch. With the source of (20) returned to it,

$$\begin{aligned} Y'_{gd} &= -Y_{12} + j\omega\left(G_{ds}\tau_t/2\right)k(\omega)/(1 + j\omega\tau_{ds}) \\ C_{gd} &= -\frac{1}{\omega\,\mathrm{Im}\{1/Y'_{gd}\}}, \quad R_{gd} = \mathrm{Re}\{1/Y'_{gd}\} \end{aligned} \tag{A5}$$

over the band.

5) The second pass. The source is removed from the two branches it entered with reversed sign,

$$\begin{aligned} Y'_{gs} &= Y_{gs} - j\omega\left(G_{ds}\tau_t/2\right)k(\omega)/(1 + j\omega\tau_{ds}) \\ Y'_m &= Y_m + j\omega\left(G_{ds}\tau_t/2\right)k(\omega)/(1 + j\omega\tau_{ds}) \end{aligned} \tag{A6}$$

and steps 2 and 3 are repeated on the primed branches. At the bias point above, the first repetition changes $C_{gs}$ by 17 fF, $R_{gs}C_{gs}$ by 3.5 fs, and $\tau_t$ by 6 fs, and a second changes $\tau_t$ by less than 1 fs, so two passes suffice.

6) The lag of $v^*_{ds}$ and $C_{ds}$. Every current moved by a drain modulation is driven by $v^*_{ds} = v_{ds}/(1 + j\omega\tau_{ds})$, the voltage seen by the channel, whose lag is fixed by the gate branches,

$$\tau_{ds} = \left(R_{gs} + R_{gd}\right)C_{gd}, \quad C_{ds} = C_{ds}^0 + G_{ds}\tau_{ds} \tag{A7}$$

In saturation, $\tau_{ds}$ is below 40 fs on this device and changes $C_{ds}$ by less than 2.5 fF; on the cold channel, $\tau_{ds} = R_{ch}C_g/6$ and the shift is $C_g/6$.

7) The capacitance matrix. The elements give the entries of (1),

$$\begin{aligned} C_{11} &= C_{gs} + C_{gd} \\ C_{12} &= -C_{gd} + G_{ds}\tau_t/2 \\ C_{21} &= -C_{gd} - g_m\tau_t/2 \\ C_{22} &= C_{ds} + C_{gd} - G_{ds}\tau_t/2 \end{aligned} \tag{A8}$$

and the two consistency conditions are then checked on them (Section VII-A).

8) The circuit. Re-embedded in the series resistances, the intrinsic matrix of Fig. 6 that is compared with the data in Fig. 8 is

$$\begin{aligned} Y_{11} &= Y_{gs} + Y_{gd} \\ Y_{12} &= -Y_{gd} + j\omega\left(G_{ds}\tau_t/2\right)k(\omega)/(1 + j\omega\tau_{ds}) \\ Y_{21} &= \frac{g_m}{1 + j\omega R_{gs}C_{gs}}\,\frac{1 - e^{-j\omega\tau_t}}{j\omega\tau_t} - Y_{gd} \\ Y_{22} &= \frac{G_{ds}}{1 + j\omega\tau_{ds}} + j\omega C_{ds} + Y_{gd} \\ &\quad -j\omega\left(G_{ds}\tau_t/2\right)k(\omega)/(1 + j\omega\tau_{ds}) \end{aligned} \tag{A9}$$

where $Y_{gs}$ and $Y_{gd}$ are the series RC gate branches extracted above. The third line combines the transconductance with the full transit time and the source $i_{td}$ of (18), i.e., the transit average; in the fourth line, the first and last terms together are the output conductance with the full transit time and its drain image, both driven by $v^*_{ds}$, by (21). The factor $1/(1 + j\omega\tau_{ds})$ on the source of (20) in the second and fourth lines converts $v_{ds}$ to $v^*_{ds}$.

## ACKNOWLEDGMENT

Claude (Anthropic) was used in preparing this article to draft and edit portions of the text and to write the scripts that render the figures. The authors reviewed and revised all AI-assisted content and take full responsibility for it.